%% file: template-A4.tex
\documentclass[conference]{IEEEtran}
\usepackage{cite}
\usepackage{amsmath,amssymb,amsfonts}
\usepackage{algorithmic}
\usepackage{graphicx}
\usepackage{textcomp}
\usepackage{xcolor}
\usepackage{listings}
\usepackage{url}
\usepackage[a4paper, total={184mm,239mm}]{geometry}
\newif\ifshowchanges

\makeatletter
\newcommand{\revisedbib}[1]{\expandafter\def\csname DATE@revisedbib@#1\endcsname{}}

\let\DATE@originalbibitem\@bibitem
\def\@bibitem#1{\par\color{black}\ifshowchanges
    \ifcsname DATE@revisedbib@#1\endcsname\color{blue}\fi
  \fi
  \DATE@originalbibitem{#1}}
\makeatother
\def\BibTeX{{\rm B\kern-.05em{\sc i\kern-.025em b}\kern-.08em
    T\kern-.1667em\lower.7ex\hbox{E}\kern-.125emX}}
\lstdefinestyle{firmwarelisting}{
  basicstyle=\ttfamily\footnotesize,
  numbers=left,
  numberstyle=\scriptsize,
  numbersep=6pt,
  frame=single,
  framerule=0.4pt,
  columns=fullflexible,
  keepspaces=true,
  showstringspaces=false,
  captionpos=t,
  belowcaptionskip=0.4\baselineskip,
  xleftmargin=1.5em,
  framexleftmargin=1.3em,
  aboveskip=0.6\baselineskip,
  belowskip=0.6\baselineskip
}
\makeatletter
\let\DATE@lstmakecaption\lst@makecaption
\long\def\lst@makecaption#1#2{\DATE@lstmakecaption{#1}{#2}\par\nobreak\vskip\belowcaptionskip
}
\makeatother

\begin{document}

\title{Whisper-of-Power: A Soft-Core CPU-based Covert Channel over FPGA Power Distribution Networks}

\author{
  \IEEEauthorblockN{Roozbeh Siyadatzadeh\IEEEauthorrefmark{1},
    Fatemeh Mehrafrooz\IEEEauthorrefmark{1},
    Nele Mentens\IEEEauthorrefmark{1}\IEEEauthorrefmark{2},
    and Todor Stefanov\IEEEauthorrefmark{1}}
  \IEEEauthorblockA{\IEEEauthorrefmark{1}Leiden Institute of Advanced Computer Science (LIACS), Leiden University, The Netherlands}
  \IEEEauthorblockA{\IEEEauthorrefmark{2}Department of Electrical Engineering, KU Leuven, Belgium}
}

\maketitle

\begin{abstract}
\input{Sections/0_abstract.tex}

\end{abstract}

\begin{IEEEkeywords}
Multi-tenant FPGAs, Voltage-fluctuation-based covert channels, Soft-core CPUs
\end{IEEEkeywords}

\section{Introduction}
\input{Sections/1_Introduction}

\section{Related Work}
\label{sec:RelatedWork}
\input{Sections/2_RelatedWorks}

\section{Unconventional Covert Channel}
\label{sec:CovertChannelArchitecture}
\input{Sections/3_CovertChannelArchitecture}

\section{Covert Channel Evaluation}
\label{sec:Evaluation}
\input{Sections/4_Evaluation}

\section{Conclusions}
\label{sec:Conclusions}
\input{Sections/5_Conclusion}

\bibliographystyle{IEEEtran}
\bibliography{sample-base}

\end{document}

%% file: Sections/0_abstract.tex
Multi-tenant FPGA virtualization increases FPGA utilization and reduces costs for cloud FPGA-service providers. However, such virtualization poses security threats even though the tenants are logically isolated. This is because co-resident tenants inherently share the underlying Power Distribution Network (PDN) of the FPGA, thereby enabling unintended physical interactions between the logically isolated tenants that can be exploited to establish covert channels for data transmission. 
In this paper, we propose and explore an unconventional approach to establish such covert channels that uses a benign soft-core CPU, deployed in one tenant, as a transmitter and a benign Time-to-Digital Converter (TDC)-based voltage sensor, deployed in another tenant, as a receiver. 
We implement our proposed covert channel on a real FPGA platform and evaluate the performance of the channel in terms of transmission bit rate and robustness across different distances between the transmitter and receiver on the FPGA fabric, different noise levels in the fabric, and different lengths of the transmitted messages.

%% file: Sections/1_Introduction.tex
To increase Field-Programmable Gate Array (FPGA) utilization and reduce costs, cloud service providers sometimes rely on multi-tenant FPGA virtualization, allowing different users to share the same physical FPGA device at fine spatial and temporal granularity~\cite{vaishnav_survey_2018}. Despite strong logical isolation at the design and toolchain level, such sharing exposes subtle unintended physical interactions between co-resident designs that are not captured by the programming or security model of multi-tenant FPGAs. Since co-resident tenants inherently share the underlying physical infrastructure such as the Power Distribution Network (PDN) of an FPGA, memory controllers, and routing interconnects, an entirely new remote attack surface is created.

Prior work has shown that adversaries can exploit these unintended physical interactions to mount a variety of attacks. For instance, attackers can leverage shared resources to launch Denial-of-Service (DoS) attacks that make the entire FPGA unavailable, or induce sudden FPGA supply-voltage drops that cause timing faults in computations of a victim tenant~\cite{gnad_voltage_2017, provelengios_power_2020}. Furthermore, attackers can perform remote power side-channel analysis (SCA) by deploying on-chip sensors to passively record the power traces of a victim tenant, eventually extracting sensitive data like cryptographic keys~\cite{moini_voltage_2022, zhao_fpga-based_2018}. Additionally, adversaries can actively exploit the aforementioned shared physical infrastructure to establish covert channels for secret data transmission. A covert channel is an unauthorized communication link that exploits shared physical resources not intended for data transfer~\cite{gnad_voltage-based_2021}.

By intentionally modulating shared physical resources, a malicious transmitter, stealthily deployed in a victim tenant, and a receiver, deployed by an attacker in another tenant,  can effectively and secretly transfer confidential data~\cite{gnad_voltage-based_2021, schellenberg_inside_2018}. Recent works have demonstrated covert channels on FPGAs using thermal coupling~\cite{tian_temporal_2019}, long wire crosstalk~\cite{giechaskiel_leaky_2018}, and supply-voltage fluctuations~\cite{gnad_voltage-based_2021}.

Several implementations utilize dedicated power-wasting circuits, e.g., dense ring-oscillator arrays, as transmitters to create current fluctuations in the shared PDN. Since the shared PDN has non-zero impedance, these current fluctuations lead to supply-voltage fluctuations that can be observed elsewhere in the FPGA fabric~\cite{gnad_voltage-based_2021}.
A co-resident receiver can detect this fluctuation activity using an on-chip voltage sensor such as a Time-to-Digital Converter (TDC). The supply-voltage fluctuations cause variable signal propagation delay in the TDC's delay-line elements, resulting in variable digital readouts from the sensor~\cite{moini_voltage_2022}.

Although effective as transmitters, dedicated power-wasting circuits within an FPGA design can expose self-oscillator and combinational loop signatures targeted by structural design rule checkers (DRCs) and bitstream scanners.
To establish a covert channel without adding a dedicated power-wasting circuit, Gross et al.~\cite{gross_cpu_2023} use software running on the hard-core CPU of an FPGA-SoC to modulate its power consumption. They show that a TDC-based receiver in the FPGA fabric can recover the transmitted data through the shared PDN. However, this approach requires an FPGA-SoC device with a hard-core CPU and permission to execute code on it.

Therefore, in this paper, we propose a covert channel that shifts the attack surface from a hard-core CPU at a fixed location in an FPGA-SoC to a soft-core CPU already integrated into a tenant's register-transfer-level (RTL) design. The soft-core CPU can be placed in any assigned FPGA region and the same CPU design can also be synthesized for a range of FPGA families. We demonstrate that firmware running on the CPU can transmit messages via the shared PDN to a TDC-based receiver placed in another, logically isolated tenant. Nowadays, the deployment of soft-core CPUs within FPGAs is a standard and common design practice. 
Also, a TDC can be effectively used as a receiver in the covert channel. Moreover, DRCs and bitstream scanners cannot establish malicious use from the presence of a TDC alone, because TDCs are useful and legitimate circuits, for example, for time-of-flight measurement in LiDAR~\cite{huang_digital_2022}. Drewes et al.~\cite{drewes_turn_2024} demonstrate that a TDC can pass the design checks of a cloud FPGA platform.

Considering the above discussion, our unconventional approach is to generate bit-modulated supply-voltage fluctuations in the PDN of a multi-tenant FPGA by utilizing a legitimate soft-core CPU, which runs polluted firmware-level code, within a victim tenant design. Polluted firmware-level code refers to third-party bare-metal code or operating system code, executed by the soft-core CPU, including small malicious code modifications. When activated, this small malicious code intentionally alternates the CPU circuit switching activity between low activity and high activity, thereby turning an otherwise benign soft-core CPU circuit into a covert data transmitter. The challenge is how to alternate between low and high CPU circuit switching activities in order to generate two sufficiently distinct supply-voltage fluctuation patterns in the PDN that can be detected by a TDC-based receiver. The two patterns are used to encode and transmit 0s and 1s over the covert channel. Unlike dedicated power-wasting circuits, a soft-core CPU circuit exhibits modest variations in switching activity by executing firmware-level code, thus the resulting supply-voltage fluctuations are more difficult to observe and detect. 

The main novel contributions of this paper are as follows: 

\begin{itemize} 
\item We propose an unconventional covert channel for a multi-tenant FPGA that uses a benign soft-core CPU circuit, running polluted firmware-level code, as a transmitter and a benign TDC-based voltage sensor as a receiver. Our channel enables the establishment of an unauthorized data transmission link between logically isolated tenants without utilizing a dedicated power-wasting transmitter.

\item We implement our proposed covert channel on a real FPGA platform having three tenants: one hosting the transmitter, one hosting the receiver, and one used as a noise generator. We evaluate the communication reliability and robustness of the channel for different physical placements, transmitter clock frequencies, noise levels, and different lengths of the transmitted messages.

\end{itemize}

%% file: Sections/2_RelatedWorks.tex
In this section, we review prior work on attacks in multi-tenant FPGAs with a focus on voltage-fluctuation-based covert channels.

\subsection{Attacks in Multi-Tenant FPGAs}
The deployment of multi-tenant FPGAs in the cloud has sparked extensive research into physical side-channel and covert channel attacks that exploit shared on-chip infrastructure. Prior works have demonstrated that adversaries can establish unauthorized communication paths by exploiting capacitive coupling between long routing wires~\cite{giechaskiel_leaky_2018}, or by leveraging temporal heat dissipation to create thermal covert channels~\cite{tian_temporal_2019}. Moreover, in order to achieve high-bandwidth covert channels, the authors of~\cite{gnad_voltage-based_2021} exploit the shared PDN. Since all co-resident circuits draw current from the same power supply network, carefully modulated circuit switching activity in one region of the FPGA fabric can induce voltage fluctuations that are observable in another region, even without any logical connection between the regions.

To generate sufficiently strong supply-voltage fluctuations, prior voltage-based attacks have traditionally relied on dedicated power-wasting circuits. These include dense ring-oscillator (RO) arrays, combinational loops, and other custom circuit structures designed to consume or modulate the power consumption aggressively~\cite{gnad_voltage-based_2021,provelengios_power_2020}. Such circuits are effective because they create large and fast changes in current draw. However, they expose a unique structural signature, i.e., they are unusual circuits creating very high frequency signal oscillations in some of their wires rather than implementing ordinary application logic. This makes them natural targets for FPGA design rule checks, static design analysis, and bitstream scanners to flag them as 
potentially malicious circuits~\cite{la_fpgadefender_2020, chaudhuri_criticality_2023}. The work in~\cite{alrahis_malignnoma_2024} also uses graph neural networks to classify malicious fault-injection FPGA netlists.

Several works have also observed that voltage-based effects are not limited to classical RO-based transmitters. Gnad et al.~\cite{gnad_voltage-based_2021} show the feasibility of synchronous transmitter circuits in addition to RO-based transmitters. Xu et al.~\cite{xu_pwnn_2026} use adversarial input patterns to turn neural network accelerators into power-wasting circuits for fault injection, whereas our work modulates the CPU switching activity for covert communication.
Giechaskiel et al.~\cite{giechaskiel_c3_2020} encode data by varying the power drawn by a desktop CPU from the system PDN. A separate FPGA board connected to the same power supply unit senses the resulting supply-voltage fluctuations. Gross et al.~\cite{gross_cpu_2023} encode data by alternating between computation and idle periods on the hard-core CPU of an FPGA-SoC. TDC sensors in the FPGA fabric detect the resulting supply-voltage fluctuations on the same chip. Their transmitter therefore requires both an FPGA with a hard-core CPU and permission to execute code on that CPU.
Glamo\v{c}anin et al.~\cite{glamocanin_instruction-level_2023} observe instruction-dependent switching activity of RISCY and PicoRV32 soft-core CPUs using co-tenant TDC sensors. 

In contrast, we consider a case in which the transmitter can execute firmware on a soft-core CPU within its own tenant but has no access to the hard-core CPU. A TDC-based receiver placed in another, logically isolated tenant recovers the transmitted messages. We measure how switching activity in a third tenant affects the word error rate of our covert channel. Our soft-core CPU transmitter has the structural profile of an ordinary embedded control logic circuit while still causing observable supply-voltage fluctuations.

\subsection{On-Chip Voltage Sensors and TDC Tuning}
\label{sec:related_works_TDC_Tuning}
To observe supply-voltage fluctuations in the shared PDN and extract information, attackers instantiate on-chip voltage sensors inside the FPGA fabric. ROs and TDCs are widely used for this purpose because both can infer supply-voltage fluctuations from signal propagation delay variations in their circuits~\cite{moini_voltage_2022}. RO-based sensors are simple and compact but TDC-based sensors provide higher temporal resolution and better sensitivity to short voltage fluctuations, which is crucial for high-bandwidth covert channels. Moini et al.~\cite{moini_voltage_2022} compare RO- and TDC-based sensors across several FPGA families and show that TDC-based sensors can resolve short voltage drops on Xilinx Zynq and UltraScale+ devices.

In addition, recent work by Drewes et al.~\cite{drewes_turn_2024} on tunable TDCs shows that the quality of a TDC-based voltage sensor strongly depends on the phase relationship between the clock signals used within the sensor circuit, called Launch Clock and Capture Clock, and the clock signal of the target circuit, which causes the voltage fluctuations, called Target Clock. Therefore, Drewes et al. introduce and tune two TDC parameters, namely \(\theta\) and \(\phi\). Parameter \(\theta\) determines the phase relationship between
Launch Clock and Capture Clock, and parameter \(\phi\) determines the phase
relationship between Launch Clock and Target Clock.
Properly tuning \(\theta\) guarantees that 0-to-1 and 1-to-0 signal transitions of Launch Clock are observable in the TDC delay line and can be captured, thereby making the sensor operate in a non-saturated mode. Tuning \(\phi\) aligns the sensing window with the switching activity of the target circuit causing the voltage fluctuations. When the sensing window is correctly positioned to Target Clock, the sensor output will maximally change in response to the variations in current drawn by the target.

Our TDC-based voltage sensor structure, shown as Receiver Tenant in Figure~\ref{fig:method_overview}, is inspired by the aforementioned tunable TDC sensor~\cite{drewes_turn_2024}. However, the TDC tuning approach in~\cite{drewes_turn_2024} assumes that the sensor can be tuned with respect to a target transmitter whose switching activity can be deliberately activated and deactivated during the tuning procedure. This is because, 
to properly tune \(\phi\) in~\cite{drewes_turn_2024}, the approach compares sensor traces obtained when the target transmitter is disabled and enabled. The above assumption does not hold for our envisioned covert channel deployment in our multi-tenant FPGA setting. In our setting, the transmitter and receiver are deployed in different logically isolated tenants, thus the TDC-based receiver can neither observe the transmitter clock phase nor force the transmitter on and off during receiver tuning.
Therefore, we cannot perform \(\phi\) tuning in our setting. As a consequence, we use and tune only \(\theta\) to set our TDC-based receiver in a sensitive, non-saturated operation mode, and adopt Manchester-style coding to increase the channel robustness to bit transmission errors.

%% file: Sections/3_CovertChannelArchitecture.tex
This section presents our unconventional approach to construct a voltage-fluctuation-based covert channel exploiting the shared PDN between co-resident tenants on a multi-tenant FPGA.

\begin{figure*}[!t]
    \centering
    \includegraphics[width=\textwidth]{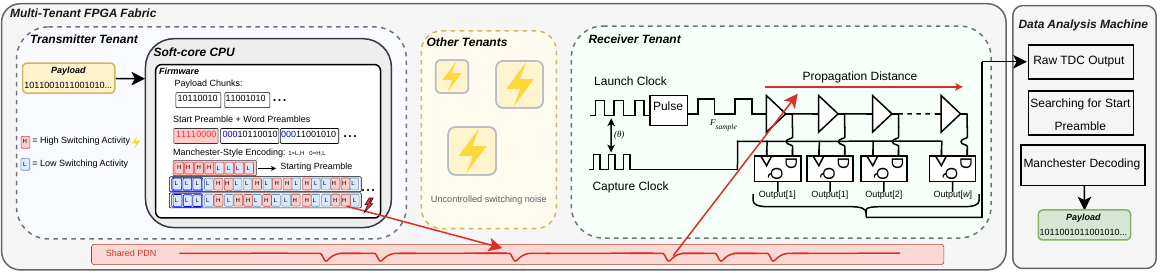}
    \caption{Overview of the proposed soft-core CPU-based covert channel in a multi-tenant FPGA.}
    \label{fig:method_overview}
\end{figure*}

\subsection{Multi-Tenant Setting and Assumptions}
\label{sec:method_threat_model}
We consider the multi-tenant FPGA setting, shown in Figure~\ref{fig:method_overview}, which has one tenant hosting the CPU-based transmitter (Transmitter Tenant), one hosting the TDC-based receiver (Receiver Tenant), and other tenants with switching activity considered as noise with respect to the covert channel. Receiver Tenant is connected to an external Data Analysis Machine (DAM) used for storage and offline processing of data coming out of the receiver. 
The transmitter ($\mathcal{T}$) is a conventional soft-core CPU which runs firmware-level code that can modulate the CPU circuit switching activity between high and low levels for a selected period of time $T_{slot}$. The receiver ($\mathcal{R}$) is a tunable TDC-based voltage sensor that detects supply-voltage fluctuations through the shared PDN. All FPGA tenants are logically isolated and cannot communicate through direct routing, shared registers, shared memory, or FPGA provider-exposed I/O interfaces.

We assume that the user of Receiver Tenant has full control over the TDC-based sensor, the tuning procedure, and the offline data processing within the DAM. In addition, this user knows the modulation and encoding schema of transmitter $\mathcal{T}$, described in Section~\ref{sec:soft_core_transmitter}. This knowledge is used during the offline data processing explained in Section~\ref{sec:tdc_receiver_calibration}. We assume that a user of a tenant cannot control the clock frequency of other tenants and none of the users have control over the physical placement of the tenants on the FPGA fabric.

\subsection{Soft-Core CPU-based Transmitter}
\label{sec:soft_core_transmitter}
\label{sec:firmware_controller}
The transmitter $\mathcal{T}$ has a typical system architecture including a benign soft-core CPU, local program and data memory, timers and other control peripherals. $\mathcal{T}$ runs firmware-level code that can be used to alternate the CPU circuit switching activity between low and high activity. Specifically designed and executed alternation can create supply-voltage fluctuations in the PDN that are modulated by the bits of a payload message. These bit-modulated fluctuations can be observed by the receiver $\mathcal{R}$ through the shared PDN, thereby transmitting the payload bits serially.

The Firmware block of the CPU in Figure~\ref{fig:method_overview} illustrates our method to create bit-modulated fluctuations in the PDN. The payload bits are divided into words (chunks), preceded by a global 8-bit start preamble (0xF0), and each word is further preceded by a short 3-bit preamble ("000"). The global start preamble is used by the DAM to identify the beginning of the data transmission and the short 3-bit preambles allow the DAM to identify word boundaries and maintain synchronization throughout the data transmission. 
The bits of the preambles are transmitted as follows: for bit value '1', high switching activity \textbf{H} in the CPU circuit is enforced for $C_{\mathrm{slot}}=T_{slot}\times f_{Tx}$ clock cycles, where $f_{Tx}$ is the clock frequency of the CPU; for bit value '0', low switching activity \textbf{L} is enforced for $C_{\mathrm{slot}}$ clock cycles. The bits of the words are transmitted by using Manchester-style encoding, i.e.,  bit value '1' is transmitted by enforcing a sequence \textbf{L}$\rightarrow$\textbf{H}, whereas bit value '0' is transmitted by enforcing the opposite sequence \textbf{H}$\rightarrow$\textbf{L}.
This encoding makes the two bit values distinguishable by the temporal order of low and high CPU circuit switching activity. Since each encoded bit contains both activity levels, the two corresponding TDC readout patterns can be compared at the receiver site and the \textbf{L}$\rightarrow$\textbf{H} pattern is decoded as `1' and \textbf{H}$\rightarrow$\textbf{L} as `0', rather than classifying a bit from one TDC readout pattern which is less robust.
Giechaskiel et al.~\cite{giechaskiel_c3_2020} and Gross et al.~\cite{gross_cpu_2023} also use Manchester encoding for CPU-to-FPGA communication.

\begin{lstlisting}[style=firmwarelisting,float=t,caption={Primitives to enforce Low/High CPU switching},label={lst:slot_activity}]
LowSwitchingActivitySlot():
  t0 = Timer()
  while Timer() - t0 < C_slot:
    nop()
HighSwitchingActivitySlot():
  t0 = Timer()
  while Timer() - t0 < C_slot:
    A[0]   = A[0]   xor 0xFFFFFFFF
    A[M-1] = A[M-1] xor 0xFFFFFFFF
\end{lstlisting}

Listing~\ref{lst:slot_activity} details the firmware code primitives that create \textbf{L} and \textbf{H}. 
Lines~1-4 enforce a low switching activity in the CPU circuit for $C_{\mathrm{slot}}$ clock cycles by repeatedly executing an inline-assembly \texttt{NOP} instruction. 
Lines~5-9 enforce a high switching activity for the same duration. In Lines~8-9, the primitive repeatedly \texttt{XOR}s an all-bits-one constant with the first and last elements of array $A[]$. Since each array element is located in the data memory and has the same bit-width as the soft-core CPU data bus, the \texttt{XOR} operation switches all bits on the data bus, while alternating between $A[0]$ and $A[M-1]$ switches bits on the address bus used to select elements of the array. We use a compiler-allocated array $A[]$ to keep the primitives portable across CPUs and linker scripts by avoiding hard-coded accesses to memory regions.

\subsection{TDC-based Receiver}
\label{sec:tdc_receiver_calibration}
The Receiver Tenant, shown in Figure~\ref{fig:method_overview}, hosts our TDC-based voltage sensor which is an adapted version of the tunable TDC design proposed in~\cite{drewes_turn_2024}. Our TDC design consists of a pulse generator (Pulse), a delay line with $W$ elements (the triangles in Figure~\ref{fig:method_overview}) implemented using the carry-chain modules in the FPGA, and a $W$-bit register.  
The pulse generator with input Launch Clock generates pulses with frequency $F_{\mathrm{sample}}$, which is equal to 1/4 of the Launch Clock frequency, and injects one 0-to-1 and one 1-to-0 signal transition per pulse into the first delay-line element. Each injected transition passes through several delay elements within a given time interval $\theta$, and the number of elements it passes through, we call propagation distance (PD). To measure this PD,    
at each Capture Clock rising edge having \textit{time offset} $\theta$ from the injection time of the transition, the outputs of the delay elements are stored in the $W$-bit register, thereby capturing one TDC readout. The corresponding PD is computed from the readout as follows

\begin{equation}
\begin{aligned}
\mathcal{D} &= \{i\in[2..W]\mid w_i\neq w_{i-1}\},\\
\mathrm{PD} &= \begin{cases}
                W, & \mathcal{D}=\varnothing,\\
                \min\mathcal{D}, & \text{otherwise}.
             \end{cases}
\end{aligned}
\end{equation}
where $w_i$ is the \textit{i-}th bit in the \textit{W}-bit register.

The PD changes with variations in the supply voltage that can be influenced by the transmitter $\mathcal{T}$ via the shared PDN. 
Alternating the transmitter between \textbf{L} and \textbf{H} causes supply-voltage fluctuations. During \textbf{H}, the increased current draw causes a temporary supply-voltage drop that slows down the signal propagation through the delay line. As a consequence, a 0-to-1 or 1-to-0 transition passes fewer delay elements before it is captured resulting in smaller PD.

In Section~\ref{sec:related_works_TDC_Tuning}, we explain the importance of the time offset (parameter) $\theta$ for proper sensor operation. To set our TDC-based sensor in a highly sensitive, non-saturated operation mode, we tune the value of $\theta$ such that an injected 0-to-1 or 1-to-0 transition does not pass all $W$ delay elements before the outputs of the elements are captured in the $W$-bit register. More specifically, during our tuning procedure, we change the value of $\theta$ step-wise starting from 0 and incrementing it with $\delta$. 
At each step $s$ with corresponding value $\theta_s = s\times \delta$, we capture a trace $Trace_s$ containing $N_{\mathrm{slot}} = round\!\left(T_{slot}\times f_{Rx}\right)$ number of readouts from the TDC, where $f_{Rx}$ is the frequency of Capture Clock and $T_{slot}$ is the time duration of the slot in the modulation schema used by transmitter $\mathcal{T}$. We take all traces in which not all readouts have PD = $W$. 
For every such trace, we compute the mean value of PDs considering the readouts with PD~$\neq W$. For our TDC, we select and use the value $\theta_s$ associated with $Trace_s$ whose PD mean value is the closest to $W/2$. 

During data transmission, the receiver $\mathcal{R}$ sends raw $W$-bit TDC readouts in a sequence to the DAM which stores the readouts for offline processing. The DAM starts the processing with feature extraction followed by Manchester-style decoding to obtain the transmitted words of the payload. The DAM takes the stored sequence of readouts and performs the feature extraction in three steps. First, it groups consecutive TDC readouts into blocks. 
The number of TDC readouts in each block is $N_{\mathrm{slot}} = round\!\left(T_{slot}\times f_{Rx}\right)$.

In the second step, for each block $B_j$, the DAM calculates one feature $E_j$, which is the mean of a set of PD values, as follows 
\begin{equation}
    E_j=\mathrm{mean}\{\mathrm{PD}_r~|~r\in [1..N_{slot}]\wedge\mathrm{PD}_r\neq~W\},
    \label{eq:edge_travel_feature}
\end{equation}
where $\mathrm{PD}_r$ denotes the PD value calculated from TDC readout $r$.
TDC readouts with $\mathrm{PD}_r=W$ are excluded from Eq.~\ref{eq:edge_travel_feature} because they do not contain a captured transition. 

In the third step, the DAM searches for the global 8-bit start preamble, "11110000", which is transmitted over the PDN by switching the CPU activity between \textbf{H} and \textbf{L} following the pattern "\textbf{H} \textbf{H} \textbf{H} \textbf{H} \textbf{L} \textbf{L} \textbf{L} \textbf{L}". 
Activity \textbf{H} produces a block $B_j$ of TDC readouts with smaller $E_j$ compared to a block produced by \textbf{L}.
Considering the above reasoning, the DAM tries to find a sequence of 8 blocks $B_{a+0}B_{a+1}B_{a+2}B_{a+3}B_{a+4}B_{a+5}B_{a+6}B_{a+7}$, where the corresponding $E_{a+0}$, $E_{a+1}$, $E_{a+2}$, and $E_{a+3}$ are smaller than all $E_{a+4}$, $E_{a+5}$, $E_{a+6}$, and $E_{a+7}$. Such 8-block sequence will be designated as a start preamble with $a$ being the index of the first block in the preamble. The DAM searches for such 8-block sequence by sliding a window of 8 blocks, with a step of one block, over the sequence of all blocks $B_j$ annotated with their computed features $E_j$. For every 8-block window with index of its first block $a$, a score $S(a)$ is computed as follows  
\begin{equation}
    S(a)=\sum_{i=4}^{7}E_{a+i}-\sum_{j=0}^{3}E_{a+j}.
    \label{eq:start_preamble_alignment}
\end{equation}
After scoring all 8-block windows, DAM selects $a^\star$ = $\arg\max_a S(a)$ as the index of the first block of the global preamble.

The DAM continues with decoding the transmitted words of the payload. Starting from block $B_{a^\star+8}$, the DAM divides the sequence of blocks into chunks where each chunk contains $3+2\times K$ blocks; 3 blocks correspond to the 3-bit synchronization preamble "000", and the following $2\times K$ blocks correspond to a Manchester-style encoded $K$-bit word. For every chunk, DAM verifies the synchronization preamble using the first five blocks (preamble + first encoded bit) and their corresponding features $E_{0}$, $E_{1}$, $E_{2}$, $E_{3}$, and $E_{4}$. If $E_{0}$, $E_{1}$, and $E_{2}$ are greater than the smallest among $E_{3}$ and $E_{4}$, the chunk is marked as \textit{verified} because the 3-block preamble checks out and the following $2\times K$ blocks can be used to decode the $K$-bit word. Otherwise, the chunk is marked as \textit{non-verified}. A non-verified chunk indicates a synchronization error or the end of the transmission.      
Within each verified chunk, the DAM removes the three preamble blocks and processes the remaining $2\times K$ blocks as a sequence of $K$ number of pairs, where each pair has index $k\in [0..K-1]$. 
The $k$-th pair of blocks corresponds to the $k$-th encoded bit of the word and includes blocks $B_{2k}$ and $B_{2k+1}$ with corresponding features $E_{2k}$ and $E_{2k+1}$.
For each $k\in [0..K-1]$, the DAM performs  Manchester-style decoding as follows: the $k$-th pair is replaced by a bit with position \textit{k} in the decoded word, and the bit value is set to '1' if $E_{2k} > E_{2k+1}$, otherwise the bit value is set to '0'.

%% file: Sections/4_Evaluation.tex
\begin{figure*}[!t]
    \centering
    \begin{minipage}[b]{0.291\textwidth}
        \centering
        \includegraphics[width=\linewidth]{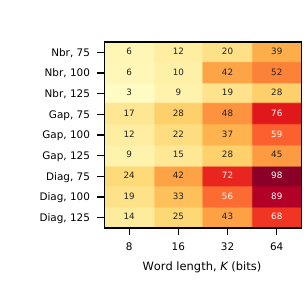}
        \par\vspace{-3.0ex}\small\textbf{(a)}
    \end{minipage}\hfill\begin{minipage}[b]{0.39\textwidth}
        \centering
        \includegraphics[width=\linewidth]{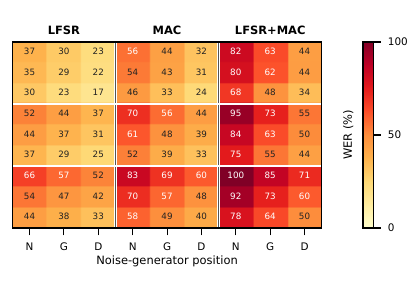}
        \par\vspace{-3.0ex}\small\textbf{(b)}
    \end{minipage}\hfill\begin{minipage}[b]{0.318\textwidth}
        \centering
        \includegraphics[width=\linewidth]{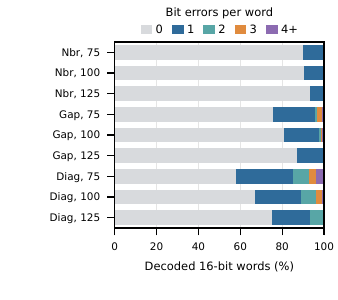}
        \par\vspace{-3.0ex}\small\textbf{(c)}
    \end{minipage}
    \caption{Communication reliability of the covert channel: (a) Word Error Rate (WER) for different configurations; (b) WER under LFSR, MAC, and LM noise; and (c) distribution of the number of bit errors per decoded 16-bit word.}
    \label{fig:eval_results}
\end{figure*}

\subsection{Experimental Setup}
We implement the multi-tenant setting and our covert channel, shown in Figure~\ref{fig:method_overview}, on an AUP-ZU3 board containing Xilinx Zynq UltraScale+ XCZU3EG FPGA. Transmitter Tenant hosts a Xilinx MicroBlaze CPU core, Receiver Tenant hosts our TDC-based voltage sensor, and Other Tenants hosts one of the following three noise generators: a 16-bit linear feedback shift register (LFSR), a multiply-accumulate (MAC) circuit, or both (LM) operating in parallel. The LFSR has sequential and XOR logic that shifts the state and calculates XOR feedback implemented with 5 LUTs. The MAC has arithmetic logic and memory, performing a pipelined 16-bit-by-16-bit multiplication with 32-bit addition while reading and updating two 256-entry operand memories and one 256-entry result memory, all implemented with 510 LUTs and one DSP48E2. 
These generators create different levels of circuit switching activity (noise) using sequential logic, arithmetic and memory operations common in real applications. The noise generators run at a 100 MHz clock frequency. 

The TDC delay line is implemented with eight UltraScale+ \texttt{CARRY8} modules connected in a chain. Each module provides eight delay elements, thus $W=64$. The Capture Clock frequency $f_{Rx}$ is set to $100~MHz$, thus the receiver $\mathcal{R}$ acquires and sends to the DAM one 64-bit TDC readout per cycle with duration $10~ns$. The Launch Clock frequency is set to $50~MHz$. In order to have an as reliable as possible data transmission, the transmitter $\mathcal{T}$ has to use time duration $T_{slot}=10.24~\mu\mathrm{s}$ or higher when enforcing high (\textbf{H}) or low (\textbf{L}) CPU switching activity during the bit-modulated data transmission. It is worth noting that the transmitter $\mathcal{T}$ and the receiver $\mathcal{R}$ use separate and independent clock generators, and their clocks are not synchronized with each other.

Finally, we experiment with many configurations combining different noise generators, different physical placements of $\mathcal{R}$ and $\mathcal{T}$ on the FPGA fabric, and different clock frequencies $f_{Tx}$ of the transmitter $\mathcal{T}$ (MicroBlaze CPU). 
For every experimental configuration, we tune the $\theta$ parameter of our TDC-based voltage sensor in a step-wise manner using step $\delta\approx14.88~ps$ as described in Section~\ref{sec:tdc_receiver_calibration}.    

\subsection{Communication Reliability and Robustness}
\label{sec:reliability}
We evaluate the communication reliability of the channel by computing the word error rate (WER), which is the fraction of incorrectly decoded words by the DAM out of 10000 randomly generated, encoded, and transmitted words as payload. WER is computed for different experimental configurations where each configuration is determined by the tuple of configuration parameters $(P_{TxRx}, f_{Tx},K) \in S_{PTR}\times S_f\times S_{K}$. Parameter $f_{Tx}$ is the clock frequency of $\mathcal{T}$ in MHz, $K$ is the length of the word in bits, and $P_{TxRx}$ is the placement of $\mathcal{T}$ and $\mathcal{R}$. We set $S_f = \{75,100,125\}$, $S_K = \{8,16,32,64\}$, and $S_{PTR} = \{Nbr,Gap,Diag\}$. The meaning of the placement values in $S_{PTR}$ is related to the 2D-grid of eight clock regions in the XCZU3EG FPGA fabric as follows: \emph{Nbr} means that $\mathcal{T}$ and $\mathcal{R}$ are placed in adjacent clock regions on the grid, \emph{Gap} means that $\mathcal{T}$ and $\mathcal{R}$ are separated by one clock region along one grid axis; and \emph{Diag} means that they are separated along both grid axes.

In Figure~\ref{fig:eval_results}(a), we present a heat map reporting the WER for 36 experimental configurations determined by all possible parameter tuples $(P_{TxRx},f_{Tx},K)$. 
Averaged over all $(f_{Tx},K)$ combinations with fixed placement $P_{TxRx}$, WER is $20.5\%$, $32.9\%$, and $48.6\%$ for the $Nbr$, $Gap$, and $Diag$ placements, respectively. This increase of WER with  the increase of the physical distance between $\mathcal{T}$ and $\mathcal{R}$ shows that the communication reliability of the channel decreases. Averaged over all $(P_{TxRx},K)$ combinations with fixed $f_{Tx}$, WER is $40.1\%$, $36.4\%$, and $25.5\%$ at $\mathcal{T}$ clock frequency of $75$, $100$, and $125$~MHz, respectively. This decrease in WER with increasing $f_{Tx}$ occurs because enforcing \textbf{H} in the CPU circuit for time duration $T_{slot}=10.24~\mu\mathrm{s}$ at higher frequency $f_{Tx}$ causes stronger supply-voltage fluctuations compared to \textbf{L}, making \textbf{H} and \textbf{L} more distinguishable. Averaged over all $(P_{TxRx},f_{Tx})$ combinations with fixed word length $K$, WER is $12.2\%$, $21.9\%$, $40.5\%$, and $61.6\%$ for 8-, 16-, 32-, and 64-bit word, respectively. 
For 16-bit words, Gross et al.~\cite{gross_cpu_2023} show a word success rate of approximately $90\%$, corresponding to a WER of approximately $10\%$. Our minimum WER for the same word length is $9\%$, compared with the average of $21.9\%$ across the nine placement and clock-frequency combinations in Figure~\ref{fig:eval_results}(a).
Longer words contain more encoded bits and therefore provide more opportunities for at least one bit to be wrongly decoded, which causes the whole word to be counted as incorrectly decoded. Although 8-bit words achieve the lowest WER, every word requires a fixed 3-bit synchronization preamble. Therefore, we use 16-bit words in the remaining experiments as a balanced trade-off between communication reliability and synchronization overhead.

To determine whether incorrectly decoded words contain isolated or widespread bit errors, we count the number of erroneous bits in each decoded 16-bit word belonging to the set of $10000$ words for every parameter combination $(P_{TxRx},f_{Tx})$. The horizontal bars in Figure~\ref{fig:eval_results}(c) summarize the results for all nine $(P_{TxRx},f_{Tx})$ combinations. Every bar shows a breakdown of the $10000$ decoded 16-bit words into percentage of words with zero, one, two, three, or more bit errors. 
Across all nine combinations, single-bit errors (the blue portion of a bar) are the most dominant  
in the incorrectly decoded words. 
This observation is encouraging because a lightweight error correction mechanism can be applied to improve the communication reliability of the channel. For example, using a Hamming single-error-correcting, double-error-detecting (SECDED) code~\cite{hsiao_class_1970} requires six parity bits per 16-bit word, thereby producing a 22-bit codeword that corrects one-bit errors and detects two-bit errors. Such error correction mechanism leads to a reasonable 37.5\% overhead in terms of transmitted extra bits. 
Thus, SECDED could be used to trade the payload transmission bit rate for reliability, i.e., the parity-bits overhead reduces this transmission bit rate but correcting the dominant single-bit errors would increase the fraction of correctly decoded words and reduce the post-correction WER.

To evaluate the robustness of our channel to noise, we extend the experimental configurations by including a noise generator $NG$ and its placement $P_{NG}$, yielding tuples $(P_{TxRx},f_{Tx},K,NG,P_{NG}) \in S_{PTR}\times S_f\times S_K\times S_{NG}\times S_{PNG}$. Set $S_K=\{16\}$, $S_{NG}=\{LFSR,MAC,LM\}$, $S_{PNG}=\{N,G,D\}$, and all remaining sets are the same as defined above. In set $S_{PNG}$, the placements $N$, $G$, and $D$ mean that the noise generator and $\mathcal{R}$ are: placed in adjacent clock regions on the grid ($N$); separated by one clock region along one grid axis ($G$); and separated along both grid axes ($D$).

In Figure~\ref{fig:eval_results}(b), we present a heat map reporting the WER for 81 experimental configurations determined by all possible parameter tuples $(P_{TxRx},f_{Tx},K,NG,P_{NG})$. 
Averaged over all $(P_{TxRx},f_{Tx},K,P_{NG})$ combinations with the same noise generator $NG$, WER is $37.6\%$, $49.6\%$, and $66.3\%$ for the LFSR, MAC, and LM generator, respectively. These results show that increasing the noise level decreases, sometimes significantly, the channel reliability, especially when the noise generator is in a close proximity to $\mathcal{R}$, and $\mathcal{T}$ is far away from $\mathcal{R}$. In the worst case, when $\mathcal{T}$ and $\mathcal{R}$ are placed diagonally on the grid, $f_{Tx}=75~MHz$, and the noise generator LM is placed in adjacent clock region to $\mathcal{R}$, the WER reaches $100\%$ meaning no word is decoded correctly. Across all incorrectly decoded 16-bit words, the number of erroneous bits per word is $2$, $4$, or $5$ which indicates that our channel is not robust to high noise levels and the robustness cannot be improved by utilizing SECDED.

\subsection{Transmission Bit Rate}
Finally, we quantify the nominal payload transmission bit rate $R_{\mathrm{pld}}$ of our channel. 
For a payload containing $N_{\mathrm{w}}$ number of $K$-bit words, $R_{\mathrm{pld}}$ is computed as follows: $R_{\mathrm{pld}}=N_{\mathrm{w}}\times K/(T_{slot}\times (8+N_{\mathrm{w}}(3+2\times K)))$.
This is because transmitting the $N_{\mathrm{w}}\times K$ bits of the payload takes  $8+N_{\mathrm{w}}\times (3+2\times K)$ number of time slots $T_{slot}$: eight for the global start preamble, three per word for the synchronization preamble, and two per Manchester-style-encoded bit of a word. In our experiments, $N_\mathrm{w}=10000$, $K=16$, and $T_{slot}=10.24~\mu\mathrm{s}$, resulting in $R_{\mathrm{pld}}=44.64$~Kbits/s. 
For comparison,~\cite{gnad_voltage-based_2021} reports $5$ to $8$~Mbits/s.
For a CPU-based transmitter, Gross et al.~\cite{gross_cpu_2023} report a transmission bit rate of $47.1$~Kbits/s with bare-metal software. They derive this rate from the duration of an encoded bit and report word success separately. Our nominal payload rate of $44.64$~Kbits/s includes the global and per-word preambles.

%% file: Sections/5_Conclusion.tex
This paper demonstrates that a conventional soft-core CPU running polluted firmware-level code can establish a voltage-fluctuation-based covert channel with a TDC-based receiver on a multi-tenant FPGA without dedicated power-wasting circuits. 
On an AUP-ZU3 FPGA board, the channel has a nominal payload transmission bit rate of $44.64$~Kbits/s and a minimum WER of $9\%$ for 16-bit words. Reliability decreases with increasing transmitter/receiver distance, word length, and noise, but improves at higher transmitter clock frequencies.